\documentclass[
  aps,
  prd,
  reprint,
  nofootinbib,
  floatfix,
  longbibliography,
  superscriptaddress
]{revtex4-2}

\usepackage{graphicx}
\usepackage[T1]{fontenc}
\usepackage[utf8]{inputenc}
\usepackage[UKenglish]{babel}
\usepackage{placeins}
\usepackage[shortlabels]{enumitem}
\usepackage[binary-units=true]{siunitx}
\usepackage{color}
\usepackage[dvipsnames]{xcolor}
\usepackage{amsmath}
\usepackage{amssymb}
\usepackage{amsthm}
\usepackage{amsfonts}
\usepackage{mathtools}
\usepackage{mathrsfs}
\usepackage{bbold}
\usepackage{dsfont}
\usepackage{braket}
\usepackage[ruled,lined]{algorithm2e}
\usepackage{nicefrac}
\usepackage[pdftex,
pdftitle={BARK},
bookmarks,
linkcolor=Blue,
urlcolor=blue,
colorlinks]{hyperref}
\usepackage{cleveref}
\usepackage{orcidlink} 

\crefname{section}{Sec.}{Secs.}
\Crefname{section}{Section}{Sections}
\crefname{appendix}{App.}{Apps.}
\Crefname{appendix}{Appendix}{Appendices}
\crefname{subappendix}{App.}{Apps.}
\Crefname{subappendix}{Appendix}{Appendices}
\crefname{equation}{Eq.}{Eqs.}
\Crefname{equation}{Equation}{Equations}
\crefname{figure}{Fig.}{Figs.}
\Crefname{figure}{Figure}{Figures}
\crefname{algorithm}{Alg.}{Algs.}
\Crefname{algorithm}{Algorithm}{Algorithms}

\DeclareMathOperator*{\argmax}{arg\,max}

\DeclarePairedDelimiter\abs{|}{|}
\DeclarePairedDelimiter\norm{\lVert}{\rVert}

\DeclareMathOperator{\ord}{\mathcal{O}}
\newcommand{\ordnung}[1]{\ensuremath{\ord\left(#1\right)}}

\newcommand{\br}[1]{\ensuremath{\left(#1\right)}}

\theoremstyle{definition}

\theoremstyle{remark}

\newcommand{\TRA}{\affiliation{Transdisciplinary Research Area "Building Blocks of Matter and Fundamental Interactions" (TRA Matter), University of Bonn, 53115 Bonn, Germany}}

\newcommand{\HISKP}{\affiliation{Helmholtz Institute for Radiation and Nuclear Physics (HISKP), University of Bonn, 53115 Bonn, Germany}}

\newcommand{\Mainz}{\affiliation{
 QUANTUM, University of Mainz, Department of Physics, Staudingerweg 7, Germany
}}

\newcommand{\Boston}{\affiliation{Khoury College of Computer Sciences, Northeastern University, \#202,
West Village Residence Complex H, 440 Huntington Ave, Boston,
02115, MA, USA}}

\begin{document}

\title{Classical Versus Quantum Bitstring Selection\\ for Sample-Based Krylov Diagonalization}

\author{Emil Otis Rosanowski~\orcidlink{0009-0002-4072-2801}}
\thanks{These authors contributed equally as first authors}
\email{erosanow@uni-bonn.de}
\email{jeisinge@uni-mainz.de}
\email{ostmeyer@hiskp.uni-bonn.de}
\TRA
\HISKP

\author{Jurek Eisinger~\orcidlink{0009-0008-9144-9052}}
\thanks{These authors contributed equally as first authors}
\email{erosanow@uni-bonn.de}
\email{jeisinge@uni-mainz.de}
\email{ostmeyer@hiskp.uni-bonn.de}
\Mainz

\author{Johann Ostmeyer~\orcidlink{0000-0001-7641-8030}}
\thanks{These authors contributed equally as first authors}
\email{erosanow@uni-bonn.de}
\email{jeisinge@uni-mainz.de}
\email{ostmeyer@hiskp.uni-bonn.de}
\HISKP

\author{Lena Funcke~\orcidlink{0000-0001-5022-9506}}
\TRA
\HISKP

\author{Tobias Hartung~\orcidlink{0000-0001-6133-5232}}
\affiliation{Department of Computing, Northeastern University–London, Devon House, St Katharine Docks, London E1W 1LP, United Kingdom}
\Boston

\author{Ferdinand Schmidt-Kaler~\orcidlink{0000-0002-5697-2568}}
\Mainz

\date{\today}

\begin{abstract}
  Sample-based Krylov quantum diagonalization (SKQD)~\cite{Yu:2025czp} uses quantum real-time evolution to identify
  computational basis states, onto which the Hamiltonian is then projected and diagonalized classically. While SKQD provably converges in polynomial time under assumptions on ground-state sparsity, initial-state overlap and the spectral gap, it remains unclear whether similar performance could not be achieved with a fully classical algorithm. To address this, we introduce the Bitstring-based Algorithm for Recursive Krylov Space Sampling (BARK), a simple graph-search algorithm building the subspace based on the connectivity structure of the Hamiltonian. It is physically motivated through imaginary-time evolution, which, unlike the real-time evolution in SKQD, explicitly drives towards the ground state.
  We show that BARK achieves lower median infidelities and a higher convergence rate and follows the optimal ordering of bitstrings more closely for various Heisenberg Hamiltonians, while showing less dependence on the choice of the initial state. As a practical example, we include the 49-qubit Hamiltonian used by Ref.~\cite{Kirby2026} to show BARK outperforming SKQD. 
  Overall, for the physically motivated Hamiltonians
  studied here, we find no benefit from SKQD’s
  quantum time evolution, and recommend classical
  algorithms.
\end{abstract}

\maketitle

\section{Introduction}
\label{sec:intro}

The determination of the low-energy spectrum of Hamiltonians is a key challenge in various application scenarios, from particle and condensed-matter physics to quantum chemistry and material science. 
Since the Hilbert space grows exponentially with system size, exact diagonalization quickly becomes infeasible on classical computers. Approximate classical methods such as tensor networks~\cite{Orus:2018dya,Ba_uls_2023} and quantum Monte Carlo \cite{Becca_Sorella_2017} are highly successful in many settings, but are limited by entanglement growth and the sign problem \cite{PhysRevLett.94.170201}, respectively. Quantum algorithms are hoped to provide an advantage in such regimes. The best-known quantum algorithm, quantum phase estimation~\cite{Kitaev:1995qy}, remains impractical on current noisy intermediate-scale quantum (NISQ) devices~\cite{Preskill:2018jim} due to the large circuit depths required (see, e.g., Refs.~\cite{Lin:2021rwb, Ding:2022xue}). Hybrid quantum-classical methods, such as the Variational Quantum Eigensolver (VQE)~\cite{Peruzzo:2013bzg}, are more hardware efficient but rely on noisy parametric optimization and extensive sampling of observables, resulting in unfavorable scaling, long runtimes and barren plateaus~\cite{Wang:2020yjh, Anschuetz:2022wvo}.

Krylov Quantum Diagonalization (KQD) is another hybrid method, designed to obtain the low-energy eigenstates on pre-fault-tolerant quantum devices~\cite{Parrish:2019ruc,Motta:2019yya,Evangelista:2019ztq,deJong:2020oid,Cohn:2021pls,Seki:2021oxk,Baker:2021uul,Baker:2021ylc,Klymko:2021xoq,Jamet:2022ppb,Lee:2023xzf,Kirby:2022ncy,Shen:2022lmk,Tkachenko:2022vwn,Epperly:2021ugt,Kirby:2024roq}. Building on this idea, the Sample-based Krylov Quantum Diagonalization (SKQD) was introduced as a simpler version suitable even in the presence of limited resources and noisy hardware~\cite{Yu:2025czp}. Unlike conventional KQD, SKQD samples computational basis states from time-evolved states to construct a subspace for Hamiltonian diagonalization (see 
\Cref{sec:skqd}). This builds on the ideas of Kanno et al., who sampled a variational state obtained on a quantum computer~\cite{Kanno:2023rfr}, an idea that was extended in Ref.~\cite{Robledo-Moreno:2024pzz}. SKQD was later extended for cases where the time-evolution circuits become too long by using qDRIFT~\cite{PhysRevLett.123.070503,piccinelli2026quantumchemistryprovableconvergence}. As this extension addresses circuit depth rather than the subspace-selection mechanism studied here, we do not consider it separately.

In this manuscript, we challenge the need for quantum time evolution in SKQD's subspace construction by introducing the Bitstring-based Algorithm for Recursive Krylov Space Sampling (BARK), a simple classical graph-search algorithm that recursively selects computational basis states guided by the Hamiltonian's connectivity structure.

Although polynomial-time convergence of SKQD has been established under assumptions concerning ground-state sparsity, initial-state overlap, and spectral properties of the Hamiltonian~\cite{Yu:2025czp}, the advantage of quantum time evolution over classical selection strategies remains unclear.
In particular, real-time evolution is energy-preserving and therefore not ground-state searching. Similar doubts have previously been expressed in the context of quantum-selected CI methods in Ref.~\cite{Reinholdt:2025zpf}.

Classical selection strategies of relevant basis states have already been extensively studied in the context of selected configuration interaction (CI)~\cite{Huron1973, Tubman2016, Holmes2016} and importance truncation~\cite{Roth2007} as well as stochastic methods like full CI quantum Monte Carlo (FCIQMC)~\cite{10.1063/1.3193710,10.1063/1.4943113,10.1021/acs.jctc.8b01217}. However, rather than developing an optimal classical algorithm, our aim is to investigate how competitive even a simple classical approach can be compared to SKQD.
BARK's selection criterion is derived from imaginary-time evolution in an effective two-dimensional subspace, and accounts for both coupling strengths and diagonal energies. This allows for inexpensive subspace construction without simulating the full quantum dynamics or computing intermediate eigenstates. Imaginary-time evolution provides a natural choice for such a selection strategy, as it suppresses high-energy contributions relative to low-energy ones.

We investigate one- and two-dimensional Heisenberg Hamiltonians, and we find that BARK generally achieves significantly higher ground-state fidelities than SKQD at equal budget. Additionally, we compare to the work of Ref.~\cite{Kirby2026} to show that BARK can outperform SKQD in this 49-qubit Hamiltonian example. However, by constructing specific examples using the structure of BARK, we also show that SKQD can outperform BARK in very specific settings.
We emphasise that these examples demonstrate shortcomings of BARK (which is specifically designed to be very cheap and simple) and by no means quantum advantage of SKQD since the same Hamiltonians can be solved efficiently with other classical algorithms (see e.g.~\cite{Chin2026}).

Throughout this work, we neglect an additional cost of quantum-selected methods in general and SKQD in particular, which is absent in most classical algorithms including BARK:
SKQD and similar methods suffer from a substantial overhead through repeatedly sampling the same states, especially when a high-fidelity regime is approached~\cite{Reinholdt:2025zpf}.

This work is structured as follows. We first introduce and discuss both algorithms in \cref{sec:algorithms}. Subsequently, the choice of Hamiltonians is presented in \cref{sec:hamiltonian}. Combining this, the performance of both algorithms for these examples is shown in \cref{sec:results}, where also some limitations of our classical algorithm are explained (see \cref{sec:results-limitations}). Finally, we summarize our findings in \cref{sec:Conclusion}.

\section{Algorithms}\label{sec:algorithms}
In this section, we first review SKQD before introducing BARK. Both algorithms construct a subspace spanned by selected computational basis states but differ in their selection strategies. BARK was specifically designed as a classical alternative to SKQD's quantum sampling procedure. Readers familiar with SKQD may proceed directly to \Cref{sec:bark}.

\subsection{SKQD}\label{sec:skqd}
The Sample-based Krylov Quantum Diagonalization (SKQD)
algorithm~\cite{Yu:2025czp} utilizes the concepts of Krylov Quantum
Diagonalization (KQD)~\cite{Parrish:2019ruc, Motta:2019yya,
Evangelista:2019ztq, deJong:2020oid, Cohn:2021pls, Seki:2021oxk,
Baker:2021uul, Baker:2021ylc, Klymko:2021xoq, Jamet:2022ppb,
Lee:2023xzf, Kirby:2022ncy, Shen:2022lmk, Tkachenko:2022vwn,
Epperly:2021ugt, Kirby:2024roq} in a stochastic way.
The underlying idea of KQD is to construct a subspace
$\mathcal{K}$ in which the Hamiltonian $H$ is diagonalized,
providing approximations to its eigenvalues and eigenstates.
Different choices for the construction of this subspace exist,
such as the \textit{power Krylov space}
(see, e.g.,~\citet{Anderson:2024kfj}) or the
\textit{unitary Krylov space}
(see, e.g.,~\citet{Yoshioka:2024lle}).
While the former is usually used in classical numerical
methods, the latter is natural on a quantum computer
through Hamiltonian time evolution.

In SKQD, computational basis states are sampled from
the time-evolved states. The sampled bitstrings $\{b\}$ define a subspace
$\mathcal{K} = \mathrm{span}\big(\{\ket{b}\}\big)$, in which
the Hamiltonian is then diagonalized.
Consequently, quantum time evolution serves solely as a method to construct a subspace of the relevant bitstrings.
In contrast to conventional KQD, neither the amplitudes nor
the relative phases of the sampled bitstrings are
determined on the quantum computer.

An efficient implementation of time evolution on a quantum computer requires a sparse Hamiltonian~\cite{Lin:2022vrd,Hariprakash:2023tla,Ostmeyer:2026ckx,Wang2026HamiltonianSimulation}.
Otherwise circuits for a single time step would become exponentially deep.
Given a $d$-sparse $H$ and the very realistic condition that we have efficient classical access to the Hamiltonian matrix elements, $H$ can also be applied classically to a bitstring with runtime of $\ordnung{d}$.
This is a prerequisite for our classical algorithm, but it is also necessary in SKQD to perform the final classical diagonalisation.

The SKQD algorithm proceeds as follows~\cite{Yu:2025czp,rosanowski2025samplebasedkrylovquantumdiagonalization}:

\begin{enumerate}
    \item Prepare an initial reference state $\ket{\psi_{\rm init}}$
    on a quantum computer. In this work, the reference state
    is chosen to be a computational basis state for comparability.

    \item Starting from $\ket{\psi_{\rm init}}$, generate a set of
    time-evolved states according to
    \begin{equation}
        \label{meq:krylov-basis}
        \ket{\psi_k}
        = \left(e^{-iH\,dt}\right)^k \ket{\psi_{\rm init}},
    \end{equation}
    where $dt$ denotes the time step and
    $k \in \{0,1,\dots,K\}$ the evolution step.

    \item For each evolution step $k = 1,\dots,K$, prepare
    $\ket{\psi_k}$ a total of $n_{\rm shots}$ times and
    measure it in the computational basis. After discarding
    duplicate measurement outcomes, a set of $M_k$ unique
    bitstrings is obtained. If these bitstrings capture
    most of the probability weight of $\ket{\psi_k}$,
    the state can be approximated as
    \begin{equation}
        \ket{\psi_k} \approx
        \sum_{i=0}^{M_k-1} a_k^i \ket{b_k^i},
        \label{eq:psik}
    \end{equation}
    where the amplitudes $a_k^i$ are unknown and do not
    need to be determined.
    Instead, only the set of sampled computational basis
    states
    \begin{equation}
        \{\ket{b}\}_k =
        \{\ket{b_k^0},\dots,\ket{b_k^{M_k-1}}\}
    \end{equation}
    is retained.

    \item Construct the subspace $\mathcal{K}_k$ by
    accumulating all unique bitstrings sampled up to
    evolution step $k$,
    \begin{equation}
        \mathcal{K}_k =
        \mathrm{span}\left(
            \bigcup_{j=0}^{k} \{\ket{b}\}_j
        \right),
    \end{equation}
    where $\{\ket{b}\}_0 = \{\ket{\psi_0}\}$.
    The Hamiltonian projected onto this subspace is then
    constructed classically, with matrix elements
    \begin{equation}
        H^{\mathrm{P}}_{mn} = \bra{b_m} H \ket{b_n},
        \label{eq:HP}
    \end{equation}
    where $\ket{b_m},\ket{b_n}
    \in \bigcup_{j=0}^{k} \{\ket{b}\}_j$.

    \item Diagonalize the projected Hamiltonian
    $H^{\mathrm{P}}$ on a classical computer to obtain
    approximations to the eigenvalues and eigenstates
    of $H$.
\end{enumerate}

To understand how and why exactly SKQD works, let us first consider a very short real-time evolution.
In this case we can expand the time evolution operator
\begin{align}
	e^{-iH\,t} &= 1 -iHt + \ordnung{t^2}\,,
\end{align}
so the transition probability from the initial state $\ket{\psi_{\rm init}}$ to the bitstring state $\ket{b}$ becomes proportional to the matrix element
\begin{align}
	\abs*{\Braket{b|e^{-iH\,t}|\psi_{\rm init}} }^2 &\propto \abs*{\Braket{b|H|\psi_{\rm init}}}^2 +\ordnung{t}\,.
\end{align}
This regime can be replicated very easily with a classical algorithm and we will see later that BARK has the same limit for short imaginary times.

For longer times we enter the more interesting truly quantum-mechanical regime.
Then, a time-evolved state can be written as 
\begin{align}
	|\psi(t)\rangle &= \sum_j \gamma_j\, e^{-iE_j t}\, |\phi_j\rangle\,,
\end{align}
where $\gamma_j=\langle \phi_j|\psi_{\rm init}\rangle$ and $\ket{\phi_j}$ is an eigenstate of the Hamiltonian $H$ with eigenenergy $E_j$.
Thus, the probability to sample bitstring $b$ with eigenstate contribution $\phi_j(b)\coloneqq \braket{b|\phi_j}$ becomes
\begin{align}
	P_t(b) &= \sum_j |\gamma_j \phi_j(b)|^2 + \sum_{j\neq l} \gamma_j\gamma_l^*\,\phi_j(b)\,\phi_l(b)^* e^{-i(E_j-E_l)t}\,.\label{eq:SKQD_transition_prob}
\end{align}
We write $\Gamma_j = |\gamma_j|^2$ and $\Phi_j(b) = |\phi_j(b)|^2$.
In high dimensions after sufficiently long times, the second term in equation~\eqref{eq:SKQD_transition_prob} is essentially random.
It approximately averages to zero, so that we are left with
\begin{align}
	\lim\limits_{t\rightarrow\infty}P_t(b) \approx \bar P(b) &= \Gamma \cdot \Phi(b)\,.
\end{align}

On average, SKQD's sampling distribution inherently contains no more information about the ground state than any other eigenstate.
Bitstrings with similar structure to $|\psi_{\rm init}\rangle$ are preferred.
Therefore, if $|\psi_{\rm init}\rangle$ has large overlap with the ground state, bitstrings are preferred that also have large overlap with the ground state.
In all other cases, the ground state is suppressed.

\subsection{BARK}\label{sec:bark}
BARK is essentially an elementary graph-search algorithm, showing similarity to the Prim algorithm \cite{jarnik1930,prim_shortest_1957,kruskal_shortest_1956,dijkstra_note_1959}, but adapted to our specific problem. 

For a general overview of BARK, let $\ket{b}$ denote a computational-basis bitstring and let $H$ be the
Hamiltonian. The matrix element
\[
H_{b,b'}=\bra{b}H\ket{b'}
\]
describes how strongly $H$ connects $\ket{b'}$ and $\ket{b}$.

Let $\ket{b_{\mathrm{start}}}$ be the initial bitstring,
$\mathcal{P}$ the pool of selected bitstrings, and $\mathcal{C}$ the current
set of unselected candidates. Let $\ket{\psi_{\mathcal{P}}}$ and
$E_{\mathcal{P}}$ be the ground state and ground-state energy of $H$ restricted
to the subspace spanned by $\mathcal{P}$, respectively.
The BARK algorithm proceeds as follows:

\begin{enumerate}

  \item Initialize the pool:
  \[
  \mathcal{P}=\{b_{\mathrm{start}}\}.
  \]

  \item Let $\ell$ be the most recently selected bitstring (initially $b_{\mathrm{start}}$) and find
    $\mathcal{C}=\{b\notin\mathcal{P}:H_{b,\ell}\neq0\}$.

  \item Set the anchor value $E_a=\rm{min}_{a\in\mathcal{P}}H_{a,a}$.
  
  \item For every $b\in\mathcal{C}$, compute $\beta=2H_{b,\ell}$, $\Delta=H_{b,b}-E_a$ and $\Omega = \sqrt{\Delta^2+\abs{\beta}^2}$. For a chosen time parameter $\tau$, calculate $t=\tanh{\tau\Omega/2}$ and finally 
  \begin{equation}
	\label{eq:bark_metric}
    q(b) = \frac{\abs{\beta t}^2}{\left( \Omega+t\Delta \right)^2+\abs{\beta t}^2}.
  \end{equation}

  \item Insert each $b\in\mathcal{C}$ into a max-heap $Q$ with key $q(b)$. If $b$ is already in $Q$, increase its key to $q(b)$ if that is larger.
  
  \item Extract the bitstring with the largest key from $Q$ and add it to $\mathcal{P}$; it becomes the new $\ell$.

  \item Repeat until the budget is reached or $Q$ is empty.

\end{enumerate}

The pseudocode is presented in \cref{alg:itbark}. Intuitively, $q$ is the weight of $b$ after $|\ell\rangle$ is evolved in imaginary time with a $2\times 2$ Hamiltonian with diagonals $(E_a,H_{b,b})$ and off-diagonal $H_{b,\ell}$.
Here, the anchored energy $E_a$ prevents the algorithm from following a chain of strongly connected bitstrings with ever larger energies.

For $\tau\to0$ we arrive at an approximation $q\approx \tau^2\abs{H_{b,\ell}}^2$, which is just pure coupling strength.
Conversely, $\tau\to\infty$ yields the overlap of the candidate bitstring with the ground state of the selected subspace $q\to \frac 12 -\frac{\Delta}{2\Omega}$.
The former extreme completely disregards the diagonal elements of $H$ and a probabilistic realisation would, in fact, be equivalent to SKQD for very short real-time steps.
The latter case, on the other hand, becomes almost insensitive to the coupling strength $\abs{H_{b,\ell}}^2$ (especially for $\Delta\approx 0$).
Intermediate imaginary times present a good compromise.

\begin{algorithm}[t]
	\caption{Imaginary-time BARK (anchored, single-parent). Given a sparse Hamiltonian $H$ and an initial bitstring $s$, BARK returns a set of bitstrings that approximate the ground state support and a variational ground state energy estimator $E_P \ge E_0$. The score function $Q(x)$ is best realised through a max-heap or similar.}
	\label{alg:itbark}
	\KwIn{Sparse Hamiltonian $H$ with at most $d$ nonzeros per row, start bitstring $s$, imaginary time $\tau>0$, budget $D_{\max}$}
	\KwOut{Selected pool $P$ and variational estimate $E_P$}
	$P \gets \{s\}$,\quad $\ell \gets s$,\quad $Q \gets 0$\tcp*{key: best score so far}
	\While{$|P| < D_{\max}$}{
		$E_a \gets \min_{a\in P} H_{aa}$\tcp*{anchor energy}
		\ForAll{$x \notin P$ with $H_{x\ell} \neq 0$}{
			$\beta \gets 2H_{x\ell}$,\quad $\Delta \gets H_{xx} - E_a$\;
			$\Omega \gets \sqrt{\Delta^2 + \abs{\beta}^2}$,\quad $t \gets \tanh(\tau\Omega/2)$\;
			$q \gets \dfrac{\abs{\beta t}^2}{(\Omega+t \Delta)^2 + \abs{\beta t}^2}$\;
			$Q(x) \gets \max\br{Q(x), q}$\;
		}
		\lIf{$\forall x\notin P: Q(x) = 0$}{\textbf{break}}
      $\ell \gets \argmax_x Q(x)$\;
      $P \gets P \cup \{\ell\}$\;
	}
	$\br{E_P, \ket{\psi_P}} \gets$ lowest eigenpair of $H_P$ (Lanczos)\;
	\Return{$P$, $E_P$}
\end{algorithm}

\subsection{Scaling Analysis}\label{sec:scaling_analysis}

To compare the computational costs of SKQD and BARK, we consider a fixed final subspace dimension $D$, where $D$ denotes the number of distinct computational basis states retained. Furthermore, $d$ denotes the maximum number of non-zero Hamiltonian elements per row.

Both algorithms can be divided into three main computational steps:
the construction of the subspace, the projection of the Hamiltonian onto this subspace, and the subsequent diagonalization of the projected Hamiltonian. While the latter two steps are identical for both algorithms, the main difference lies in the construction of the subspace, which is performed using quantum resources in SKQD and purely classical computations in BARK.

For both SKQD and BARK, the projection of the Hamiltonian onto the subspace requires $\ordnung{dD}$ operations, assuming efficient access to the non-zero Hamiltonian matrix elements and efficient membership checks. In the case of dense diagonalization, the subsequent diagonalization requires $\ordnung{D^3}$ operations. Using sparse eigensolvers (Lanczos or other classical Krylov methods), this cost may be reduced, with a cost of $\ordnung{dD}$ per matrix-vector multiplication. The total cost then depends on the number of iterations required for convergence.

In practice, both algorithms also need convergence monitoring to determine when the subspace is large enough for a good approximation. This can in principle be done by diagonalization in each step. As a cheaper alternative, the energy estimator proposed in \cref{sec:energy_estimator} can be applied. Both algorithms can use the same convergence monitoring strategy. The additional computational cost, however, depends on the frequency of the energy evaluations and the dimensions of the intermediate subspaces.

The main difference in computational cost stems from building the subspace. While SKQD employs quantum time evolution and sampling for this purpose, BARK uses classical computations throughout. It evaluates at most $d$ neighboring configurations per iteration. Each score in \cref{eq:bark_metric} requires $\ordnung{1}$ operations, assuming efficient access to Hamiltonian matrix elements.

Candidates are stored in a max-heap keyed by their best score so far, with at most $\ordnung{dD}$ entries. Each iteration performs at most $d$ insert or increase-key operations and one extract-max. With a binary heap, each operation costs $\ordnung{\log(dD)}$. A Fibonacci heap performs insert and increase-key in $\ordnung{1}$ amortized time, which reduces the selection cost to $\ordnung{dD + D\log(dD)}$, at the price of a more involved implementation.

Therefore, the bitstring selection costs at most
\begin{equation}
C_{\text{BARK,select}}
=\ordnung{dD\log(dD)},
\end{equation}
with $\ordnung{dD}$ memory for the candidate data structures. No approximate eigenvectors or intermediate diagonalizations are required for the selection procedure. The parameter $\tau$ does not affect the asymptotic cost of a single run.

In SKQD, the construction of the subspace requires an additional classical step, namely the collection and deduplication of the measurement outcomes. Let $N$ denote the total number of measurement shots required to obtain a subspace of dimension $D$, including duplicate measurement outcomes.

Using a hash set, the expected cost of lookup and insertion is usually considered $\ordnung{1}$ per measurement outcome, assuming constant-time bitstring hashing and comparison. This, however, requires a priori knowledge to choose a hash size $\Omega(\log D)$ preventing significant collisions which would otherwise force an $\ordnung{D}$ comparison cost. Thus, the lookup and insertion cost for the such a hash set implementation is $\Omega(\log D)$. Alternatively, a self-balancing binary search tree guarantees a lookup and insertion cost of $\ordnung{\log D}$, with constant-time bitstring comparisons cost bounded by the bitstring length, i.e., the number of qubits. The total classical cost of collecting and deduplicating the measurement outcomes is therefore $\ordnung{N\log D}$.

The number of measurement shots $N$ required to obtain $D$ distinct bitstrings depends on the sampling distributions of the time-evolved states. In particular, repeated sampling of the same bitstrings can result in $N$ substantially exceeding $D$. In general, $N$ cannot be bounded from above in terms of $D$ alone, although using ground state sparsity assumptions and an effective fidelity threshold would imply a ``new-sample success probability'' $p$ and thus an expected upper bound $\ordnung{p^{-1}D}$ for~$N$.

Neglecting the additional cost of convergence monitoring and assuming dense diagonalization, a binary heap for BARK and a hash set for SKQD, the total classical costs can be summarized as
\begin{equation}
C_{\mathrm{classical}}
=
\mathcal{O}\left(
dD + D^3 +
\begin{cases}
dD\log(dD), & \text{BARK},\\
N\log(D), & \text{SKQD},
\end{cases}
\right)
\end{equation}
where $N\ge D$ and the difference can be very large $N\gg D$ if many duplicates are sampled.

Note that polynomial scaling of the computational cost with the subspace dimension does not imply polynomial scaling with the system size, since the subspace dimension required for convergence may itself grow exponentially.

In the regime where the final dense diagonalization dominates the computational cost, both algorithms exhibit the same asymptotic classical scaling with the subspace dimension. BARK thus replaces the quantum subspace construction of SKQD with a relatively inexpensive classical selection procedure. SKQD, in addition to the classical costs discussed here, requires quantum resources for time evolution and measurement.

\section{Hamiltonian}
  \label{sec:hamiltonian}

  For a numerical comparison of SKQD and BARK, a Heisenberg Hamiltonian like in Ref.~\cite{Misciasci:2026} is used.
  The Hamiltonian is given by
  \begin{equation}
    \begin{aligned}
      H &= \sum_{d=1}^{d_{\max}} J_d \sum_{\langle i,j \rangle_d} \left( S_i^x S_j^x + S_i^y S_j^y + \Delta S_i^z S_j^z \right) \\
      &\phantom{=} - \sum_i \left( h^x S_i^x + h^z S_i^z \right),
    \end{aligned}
  \end{equation}
  where $J_d$ is the coupling constant of the bonds of lattice distance $d$, $\Delta$ is the anisotropy parameter,
  $h^{x,z}$ are the components of the external magnetic field, and $S_i^{x,y,z}$ are the Pauli operators at site $i$.
  The sum $\langle i,j \rangle_d$ runs over pairs of sites in the lattice that are $d$ lattice steps apart, with open boundary conditions (included up to next-to-next-to-nearest neighbor,
  i.e.\ $d_{\max} \in \{1, 2, 3\}$). We consider both a one-dimensional chain and a two-dimensional rectangular lattice, where the distance is the Manhattan distance. As in
  Ref.~\cite{Misciasci:2026}, we choose the lattice size such that the total number of sites is $N$, meaning the ratio of the number of sites in both directions is variable.

  We use random $J_d$ and a random, tilted magnetic field to create various Hamiltonians and then scan through the anisotropy parameter $\Delta$, which changes the density of the ground
  state with the Hamiltonian approaching the Ising limit. We can thus create a variety of Hamiltonians with different ground state densities and vary the initial overlap. This allows us to
  investigate the various regimes of SKQD and BARK, as the performance of both algorithms is expected to depend on the density of the ground state and the initial overlap with the ground
  state.

  The system sizes considered span from $N=6$ to $N=12$ in steps of two, while the anisotropy parameter $\Delta$ is chosen to be $\Delta \in \{0, 0.5, 1, 2, 5, 10\}$. For each combination of
  $N$, lattice, $\Delta$ and $d_{\max}$, 120 runs, each given by a Hamiltonian and an initial state, are selected such that they are spread evenly over the ground state density and the
  initial overlap. To this end, candidate Hamiltonians are generated randomly with $J_d \in [-1,1]$ and a magnetic field of strength $|h| = b\,|J_1| \max(1, \Delta)$, with $b \in [0.1, 10]$
  drawn log-uniformly, which is tilted by an angle $\theta \in [0, \pi/2]$ away from the $z$ axis, i.e.\ $h^x = |h| \sin\theta$ and $h^z = |h| \cos\theta$. Candidates with a gap below
  $10^{-4}$ or a ground state consisting of a single basis state are discarded. From the remaining ones, up to six basis states with an overlap with the ground state between $10^{-4}$ and
  $0.5$ are used as initial states, chosen such that the runs evenly fill ten logarithmically spaced bins of the ground state density in $[10^{-3}, 1]$ and ten of the initial overlap in
  $[10^{-4}, 0.5]$. Here, the ground state density is the fraction of basis states whose probability in the ground state exceeds $0.1/2^N$. Consequently, $17\!,280$ different setups on
  $4\!,679$ Hamiltonians are investigated. This allows to compare the performance of both algorithms under various conditions.

  As will be shown in \cref{sec:results-limitations}, using the specific structure of BARK, examples can be found in which SKQD performs better than BARK. However, these are artificial. Therefore, the Hamiltonians here represent a more realistic case of application.

  \subsection{Numerical Setup}\label{subsec:NumSetup}

  In each case of SKQD being run, the time step $dt$ and the number of shots $n_{\rm shots}$ are scanned on a grid spanning $dt\in [0.02, 0.05, 0.15, 0.5, 1.5, 4.0, 10.0]$ and $n_{\rm shots}\in [10, 30, 100, 300, 1000]$. Afterwards, the parabolic minimum of the infidelity $1-F$ is calculated and used for both parameters. Here, the fidelity is defined as
  \begin{equation}
    F = \abs{\langle \phi | \psi_0 \rangle}^2,
  \end{equation}
  where $\phi$ is the lowest eigenvector of the projected Hamiltonian obtained by either algorithm and $\psi_0$ is the exact ground state. As we simulate SKQD classically, no hardware noise is present and this presents a best case scenario.

  For BARK, we use a fixed value of $\tau=0.3$ throughout all runs. We tested various values for this parameter but did not find strong differences in the outcome. 

  Scores within a relative $10^{-10}$ of each other are treated as tied and resolved deterministically (smallest bitstring for BARK, first grid point for SKQD's $(dt, n_{\text{shots}})$). Degenerate subspace ground states are scored by the fidelity of the full lowest eigenspace, and every SKQD repetition has its own random seed.

  The infidelity floor is chosen to be $F_{\rm floor}=10^{-16}$, meaning that we set values below this to zero. 

  \textit{Comparison at fixed budget.}
  Both algorithms are compared at a budget $D$, the number of distinct bitstrings in the subspace
  including the initial bitstring $b_0$, at $30$ logarithmically spaced values from $D=1$ to $D=2^N/2$.
  For each budget, we report the fidelity of the exact ground state with the lowest eigenvector of $H$
  projected onto the respective subspace. BARK adds exactly one bitstring per step, so its subspace
  contains exactly $D$ bitstrings. SKQD instead adds all new bitstrings of an evolution step at once,
  so its subspace grows in jumps. At budget $D$, SKQD is therefore evaluated on the subspace after the
  last evolution step whose accumulated number of bitstrings does not exceed $D$, i.e.\ its dimension
  is at most $D$; if the first step already exceeds $D$, only $b_0$ is used. If a run terminates
  earlier, because the connected sector of $b_0$ contains fewer than $D$ states, SKQD has converged,
  or the cap of $10^4$ evolution steps is reached, its final subspace is used for all larger budgets.

\section{Results}
\label{sec:results}

For a fair comparison of SKQD and BARK, we group the different setups discussed in \cref{sec:hamiltonian} in the following way: First, the data is clustered by the system size $N$, to show the similar performance across varying sizes. Building up on this, only the largest system size, namely $N=12$ is considered, as this simplifies the overview. Results for other system sizes are provided in Appendix~\ref{app:DataClustered}. From the work of Ref.~\cite{Yu:2025czp}, it is known that SKQD's performance depends mainly on the density of the ground state $\rho_0$ and its overlap with the initial state $|\langle b_0|\psi_0\rangle|^2$. Consequently, the remaining data is clustered according to these quantities. 

In all plots we show the median of the infidelity over all runs fulfilling the requirements. The bands display the range from $45-55\%$ of the runs. Since this might bias some plots, we also include the fraction of converged runs at each subspace size. In addition to the two different algorithms, SKQD (see \cref{sec:skqd}) and BARK (see \cref{sec:bark}), we also include the ceiling, given by the sum of the $D$ largest ground-state weights $|\langle b|\psi_0\rangle|^2$, which is the largest fidelity attainable by any subspace spanned by $D$ bitstrings.

\begin{figure*}
    \centering
    \includegraphics[width=\textwidth]{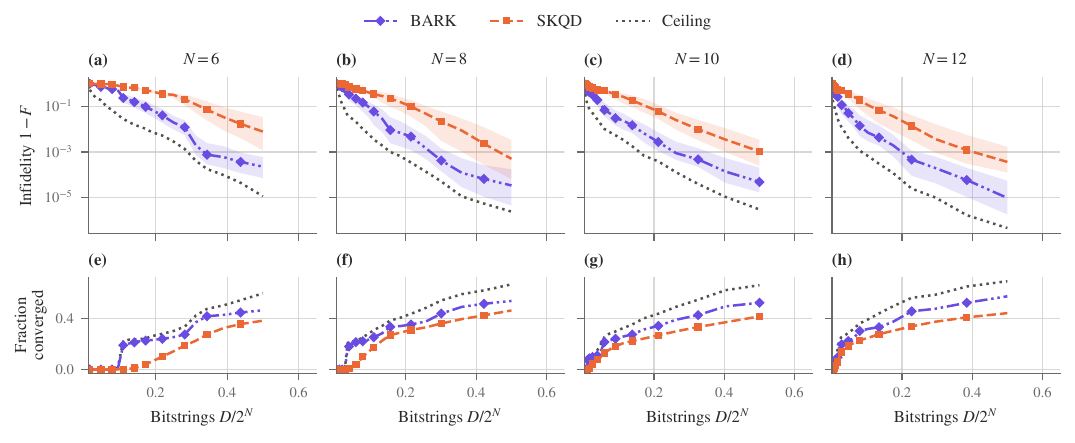}
    \caption{Results for the setups from \cref{sec:hamiltonian}. The upper row ((a)-(d)) shows the infidelity against the subspace size for system sizes of $N=6$ to $N=12$. The lower row ((e)-(h)) displays the fraction of converged runs for each algorithm. At the four system sizes $N=6,8,10,12$ we used $4320, 4316, 4305$ and $4280$ runs, respectively.}
    \label{fig:ClusteredBySystemSize}
\end{figure*}

Across the system sizes shown in \cref{fig:ClusteredBySystemSize}, both algorithms perform similarly and no qualitative differences can be made out apart from both algorithms reaching slightly lower infidelities. While SKQD does decrease the infidelity over successive iterations, it does not follow the ceiling curve. Contrary, BARK follows the trend of the optimum more closely. The convergence rate is higher for  BARK than for SKQD. With convergence we denote reaching an infidelity of less than $10^{-4}$. 
This qualitatively similar behavior across the investigated system sizes enables us to focus the following analysis on $N=12$. Larger systems have not been considered due to the necessary computation time.

\begin{figure*}
    \centering
    \includegraphics[width=\textwidth]{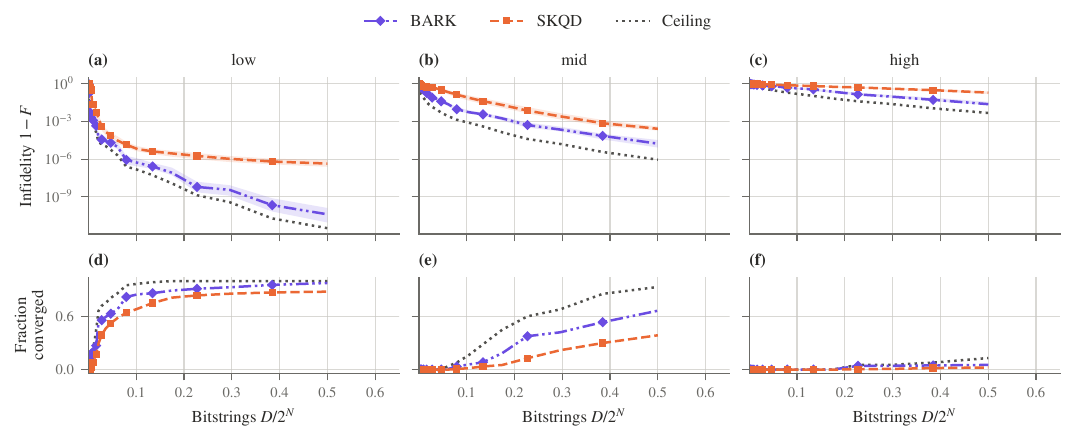}
    \caption{Infidelity and converged fraction of runs for the two different algorithms at $N=12$ clustered by the density of the ground state. Three regions are considered: (a), (d) $\rho_0\leq0.019$ ($1510$ runs); (b), (e) $0.019<\rho_0\leq 0.17$ ($1347$ runs); (c), (f) $0.17<\rho_0$ ($1423$ runs). The horizontal axis shows the subspace size. This is the same data as \cref{fig:ClusteredBySystemSize}, only clustered by density in the case of $N=12$.}
    \label{fig:ClusteredByDensity}
\end{figure*}

Moving forward, the $N=12$ data is clustered by the density of the according ground state. For an even distribution of runs, the data is split into three regions, with the cuts at $\rho_0=0.019$ and $\rho_0=0.17$. 

In \cref{fig:ClusteredByDensity}, the infidelity and fraction of converged runs in these regions are shown against the subspace size as before. As expected, both algorithms reach a higher fidelity at smaller subspace sizes if the density of the ground state is lower, since fewer bitstrings are generally necessary to approximate the ground state.
Additionally, 
BARK again follows the ceiling curve closer than SKQD. At large ground state densities, both algorithms perform similarly, with BARK still reaching a slightly lower median infidelity. 

\begin{figure*}
    \centering
    \includegraphics[width=\textwidth]{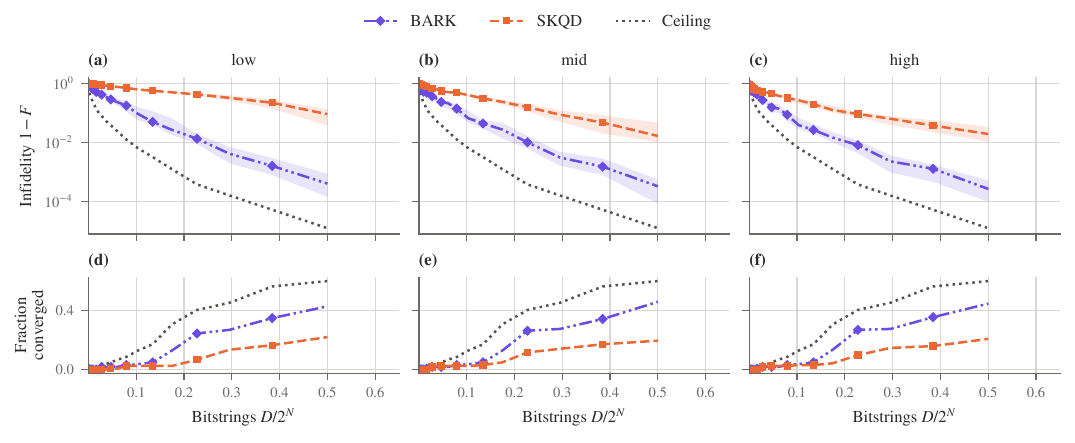}
    \caption{Infidelity and converged fraction of runs for the two different algorithms at $N=12$ clustered by the overlap of the initial state with the ground state $|\langle b_0|\psi_0\rangle|^2$. Three regions are considered: (a), (d) $|\langle b_0|\psi_0\rangle|^2\leq2.0\cdot10^{-3}$; (b), (e) $2.0\cdot10^{-3}<|\langle b_0|\psi_0\rangle|^2\leq 0.02$; (c), (f) $0.02<|\langle b_0|\psi_0\rangle|^2$. The horizontal axis shows the subspace size. For each region, $163$ runs were used. This is the same data as \cref{fig:ClusteredBySystemSize}, only clustered by initial state overlap in the case of $N=12$.}
    \label{fig:ClusteredByOverlap}
\end{figure*}

Finally, the same data is clustered by the overlap of the initial and ground state $|\langle b_0|\psi_0\rangle|^2$ in \cref{fig:ClusteredByOverlap}. 
To isolate the influence of the initial ground-state overlap, we consider only Hamiltonians for which at least one initial state is present in each overlap bin.
In case more than one initial state matches one bin, one of the runs is randomly picked. This leads to $163$ Hamiltonians being included and each plot holds one different initial state to achieve the wanted overlap with the ground state. By this, there is almost no correlation between initial overlap and sparsity of the examples as otherwise observed. 
For the range of initial overlaps considered here, varying the initial overlap has little influence on the ground-state fidelities achieved by BARK. For SKQD, a low overlap between initial and ground state leads to slower decrease of the infidelity than at higher overlap. Thus, BARK shows less dependence on the initial overlap than SKQD.

Across the investigated ensemble of Heisenberg Hamiltonians, BARK generally reaches lower infidelities and a larger fraction of converged runs at equal budget.
Further data supporting this can be found in Appendix~\ref{app:DataClustered}.

\subsection{Guided Sparse Ground State Problem}\label{sec:Kirby}

\begin{figure}
    \centering
    \includegraphics[width=\linewidth]{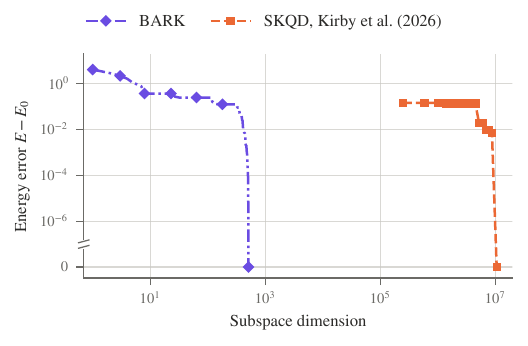}
    \caption{Application of BARK in comparison with the data shown in Ref.~\cite{Kirby2026} on their example on 49 qubits in their Fig.~3 and 4. Presented is the difference of the energy approximation at a certain subspace size to the exact result. For visibility, the markers are only set at D=1, 3, 8, 23, 64, 181 and 512, but the curve runs through all subspace sizes.}
    \label{fig:KirbyFigure}
\end{figure}

As an additional benchmark, we consider the guided sparse ground-state problem on 49 qubits of Kirby et al.~\cite{Kirby2026}. This Hamiltonian was designed to satisfy the convergence requirements of SKQD while being challenging for established selected CI methods. As noted in Ref.~\cite{Kirby2026}, classical algorithms that solve this problem do exist, and the SKQD experiment itself has since been reproduced classically in Ref.~\cite{minervini2026samplingpaulirepresentationsquantum}. Here, we examine how BARK performs on it, following the analysis of Ref.~\cite{Kirby2026} and studying the energy error as a function of subspace size (\cref{fig:KirbyFigure}). Starting from the same initial configuration, BARK selects the 512 relevant ground-state configurations first and thus reaches the exact ground-state energy at smaller subspace sizes than the SKQD hardware results reported in Ref.~\cite{Kirby2026}. Unlike the selected CI methods considered there, BARK does not choose the next bitstring based on coupling strength alone but also takes the diagonal energies into account, so the difficulty posed by this Hamiltonian does not arise. We use $\tau=0.3$ without further tuning; other values yield similar results. For details of the Hamiltonian, we refer to Ref.~\cite{Kirby2026}. 
The example in Ref.~\cite{Kirby2026} provides a well-defined benchmark, allowing for a direct comparison with BARK. We therefore restrict our comparison with published SKQD results to this example.

\subsection{Limitations} \label{sec:results-limitations} 

Despite the favorable performance of BARK for the investigated Hamiltonians, 
BARK's specific selection criterion can be exploited to create an example in which SKQD converges exponentially faster. 
Specifically, we construct a Hamiltonian in which
exponentially many bitstrings receive higher selection scores
than the relevant ground-state configurations, despite not
contributing to the ground state themselves.
This is achieved through destructive interference effects together with a tunnelling barrier that are captured
by quantum time evolution but neglected by BARK's local selection criterion. 
SKQD succeeds in this example exactly because it is not ground-state searching and randomly adds states in the vicinity while BARK cannot overcome an intermediate high energy regime. However, SKQD would also scale exponentially on average for this Hamiltonian if the initial state was picked randomly.

Counterexamples like this one are expected on general grounds: BARK is a greedy algorithm whose cost is polynomial in the number of selected bitstrings.
Estimating the ground-state energy of 2-local Hamiltonians to inverse-polynomial precision is,
however, NP-hard already for classical Ising Hamiltonians~\cite{Barahona1982} and QMA-complete in
general~\cite{KempeKitaevRegev2006}. Unless P$=$NP, there must therefore be 2-local Hamiltonians for which BARK does
not reach this precision with polynomially many bitstrings. The same applies to SKQD unless
QMA$\subseteq$BQP, which is reflected in the assumptions of its convergence
guarantee~\cite{Yu:2025czp}.
The details are discussed in Appendix~\ref{app:counterexamples}. Note, however, that this counterexample is constructed specifically to challenge BARK, it is not NP-hard and classical algorithms that solve it efficiently are readily available. We have also considered stochastic versions of BARK as well as variations with different classical selection criteria. This includes the instant energy estimator (see \cref{sec:energy_estimator}) and simply coupling based selection rules. For each of them a specific counterexample can be designed.
Challenging other classical algorithms (see, e.g.\ Ref.~\cite{Chin2026}) would generally require constructing different, algorithm-specific counterexamples.
Thus, we have no indication of a quantum advantage through SKQD.

\section{Conclusion}
\label{sec:Conclusion}

In this paper, we investigated the performance of SKQD on typical examples of physically motivated Hamiltonians in comparison to a classical subspace algorithm, called BARK. This algorithm is designed to resemble SKQD while being simpler, requiring fewer resources, and being physically motivated by imaginary-time evolution, which makes it inherently ground-state searching. Both algorithms iteratively build a subspace into which the respective Hamiltonians are projected and then diagonalized. They have the same classical cost complexities and asymptotically identical cost when dense diagonalization dominates, but BARK comes entirely without the overhead of a quantum simulation.

By this, we studied the performance with respect to the infidelity of the ground state approximation as well as the convergence rate to the correct ground state. Over various system sizes and dimensions, the Hamiltonians were clustered according to their ground state density and the overlap of the initial state and the ground state. As found, the latter only has little impact on the performance of BARK, while SKQD's performance degrades noticeably for small initial overlap. In contrast, as expected from the original work introducing SKQD (see \cite{Yu:2025czp}), both subspace algorithms struggle to reach low infidelities for dense ground-states. Over all the physics-motivated Hamiltonians, BARK reaches better fidelities and has a higher convergence rate at smaller subspaces. It follows the trend of the ideal subspace. We also studied the application of BARK to the 49-qubit Hamiltonian discussed in Ref.~\cite{Kirby2026}, where BARK reaches the ground-state energy at smaller subspace sizes. In all our benchmarks, we ignore SKQD's overhead through proposing states that had been sampled before.

For completeness, we included artificially created Hamiltonians exploiting the structure of the metric used by BARK to show that certain cases can lead to the algorithm needing an exponentially large space to approximate the ground state well. However, we note that this is only the case in specific Hamiltonians using specific initial states. The examples we could identify are classically easy to solve and thus reflect a limitation of BARK rather than a quantum advantage of SKQD as the same Hamiltonians can be solved efficiently with other classical algorithms (see e.g.~\cite{Chin2026}). In a similar way, SKQD only works under specific conditions, which are stated in the original work (see Ref.~\cite{Yu:2025czp}). Outside these conditions, polynomial-time convergence is not guaranteed. We only focused on these regions where the conditions are met as we only wanted to study the comparison with SKQD.

In conclusion, for the randomised Heisenberg instances with up to 12 sites studied here, a quantum computer is neither necessary nor beneficial for building the subspace. Our classical algorithm, requiring little resources, can outperform or match the performance of SKQD in most considered examples. As usual for a comparison between algorithms, examples can be found in which SKQD outperforms BARK.
For the physically motivated Hamiltonians studied here, however, we find no benefit from SKQD's quantum time evolution, and recommend simple classical algorithms.

\section*{Code and Data}
Implementations of all the algorithms and the data discussed in this work are available publicly \cite{BARKcode}.

\section*{Contributions}

JO questioned the usefulness of the SKQD algorithm from Ref.~\cite{Yu:2025czp}, which EOR, JE, LF and FSK had previously applied to lattice field theory in Ref.~\cite{rosanowski2025samplebasedkrylovquantumdiagonalization}. EOR and JE carried out initial checks of the algorithm. JO proposed a classical counterpart, which all authors refined together. EOR and JE implemented it and planned the studies, and EOR carried them out and processed the data. JE found counterexamples, which led JO to develop an improved algorithm that EOR implemented and tested. TH provided theoretical insight on convergence guarantees and complexities. EOR, JE and JO wrote the first draft which got revised from LF, FSK and TH. All authors discussed the results.

\begin{acknowledgments}
	We thank Lotta Mahling and Stefan Kühn for insightful discussions.
	This work was supported by the Deutsche Forschungsgemeinschaft (DFG, German Research Foundation) as part of the CRC 1639 NuMeriQS – project no. 511713970
  and under Germany’s Excellence Strategy – Cluster of Excellence ``Color meets Flavor''
  (CmF) EXC 3107 – 533766364 and Cluster of Excellence ``Matter and Light for Quantum
  Computing'' (ML4Q) EXC 2004/2 – 390534769.
  The Mainz authors acknowledge financial support from the BMBF through the projects SYNQ, IQuAn, and ATIQ.
	The authors gratefully acknowledge the access to the Marvin cluster of the University of Bonn. In this work, Claude Opus 5.5 by Anthropic and GPT-6 by OpenAI were used to find counterexamples, refine the algorithms and to assist with code development. At the writing stage, the AI tools were used to polish and reformulate text drafted by the authors. All output was reviewed and verified by the authors, who take full responsibility for the content of this work.
\end{acknowledgments}

\FloatBarrier

\bibliography{bibliography}

\appendix

\section{Clustering the Data}
\label{app:DataClustered}

The data discussed in \cref{sec:results} can be clustered according to more properties than ground state density and overlap between initial and ground state. This can in principle reveal new aspects about the performance of the different algorithms. As in \cref{sec:hamiltonian} discussed, the Hamiltonian is applied both in one and two dimensional systems, which might affect the performance. 
Since we restricted ourselves to $N=12$ before, other system sizes can also be analyzed. Finally, \cref{subapp:Statistics} discusses the impact of the choice between median and mean in the presented plots.

\subsection{Lattice Dimension}
\label{subapp:LatDim}

\begin{figure*}
    \centering
    \includegraphics[width=\textwidth]{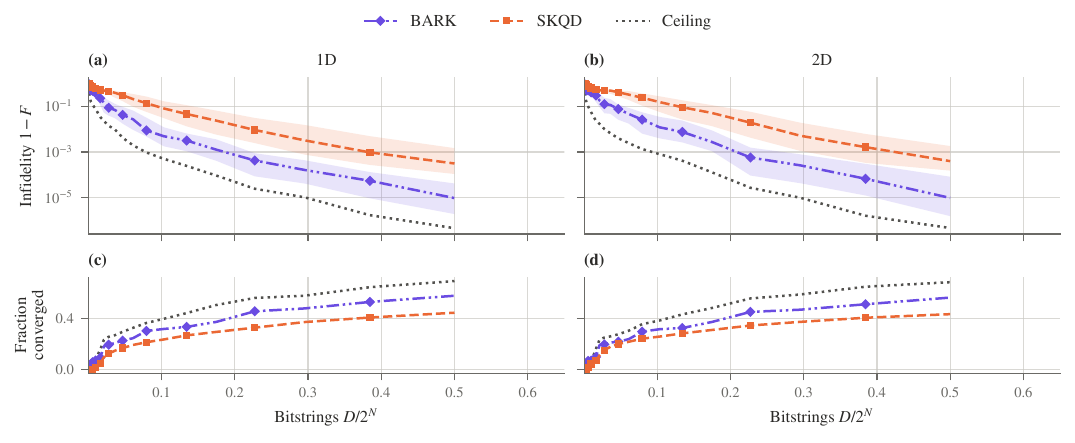}
    \caption{Infidelity and converged fraction of runs with SKQD and BARK for different lattice dimensions. The upper row (a) and (b) shows the infidelity, while the lower row (c) and (d) displays the fraction of converged runs. The horizontal axis is the subspace size. At 1D, $2143$ runs were used and at 2D $2137$. This is the same data as \cref{fig:ClusteredBySystemSize}, only clustered by system dimsension in the case of $N=12$.}
    \label{fig:LatDim}
\end{figure*}

When dividing the data into the 1D and 2D case of the Heisenberg Hamiltonian in \cref{fig:LatDim}, it is apparent that the behavior of all algorithms is qualitatively similar in both dimensions. Since the 2D case has a higher ground state density for the cases considered here, a larger subspace is needed in all cases as expected. Apart from this, the distinction of the lattice dimension does not provide new insights.

\subsection{Different System Size}
\label{subapp:DiffSysSize}

\begin{figure*}
    \centering
    \includegraphics[width=\textwidth]{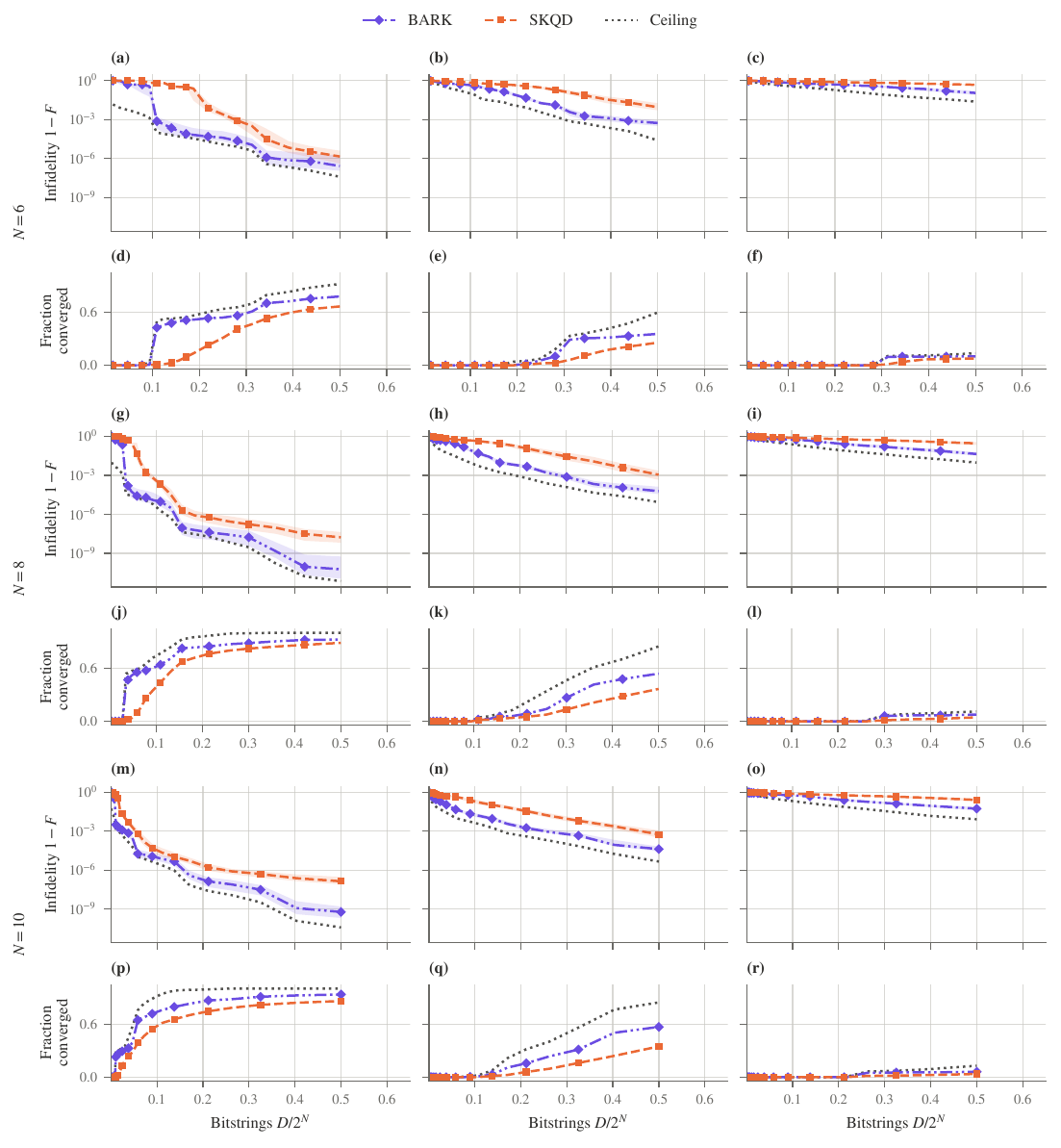}
    \caption{Infidelity and converged fraction of runs with SKQD and BARK for different system sizes. The upper part (a), (b), (c) and (d) shows $N=6$ ($\rho_0 \leq 0.11$  with $1924$ runs, $0.11 < \rho_0 \leq 0.28$ with $1036$ runs, $\rho_0 > 0.28$ with $1360$ runs), (e)-(j) show $N=8$ ($\rho_0 \leq 0.035$ with $1665$ runs, $0.035 < \rho_0 \leq 0.23$ with $1238$ runs, $\rho_0 > 0.23$ with $1413$ runs) and (k)-(p) show $N=10$ ($\rho_0 \leq 0.043$ with $1437$ runs, $0.043 < \rho_0 \leq 0.19$ with $1438$ runs, $\rho_0 > 0.19$ with $1430$ runs). Here, the ground state density is ascending from left to right. The horizontal axis is the subspace size. This is the same data as \cref{fig:ClusteredBySystemSize}, only clustered by ground state density.}
    \label{fig:SysSizGSDensity}
\end{figure*}

\begin{figure*}
    \centering
    \includegraphics[width=\textwidth]{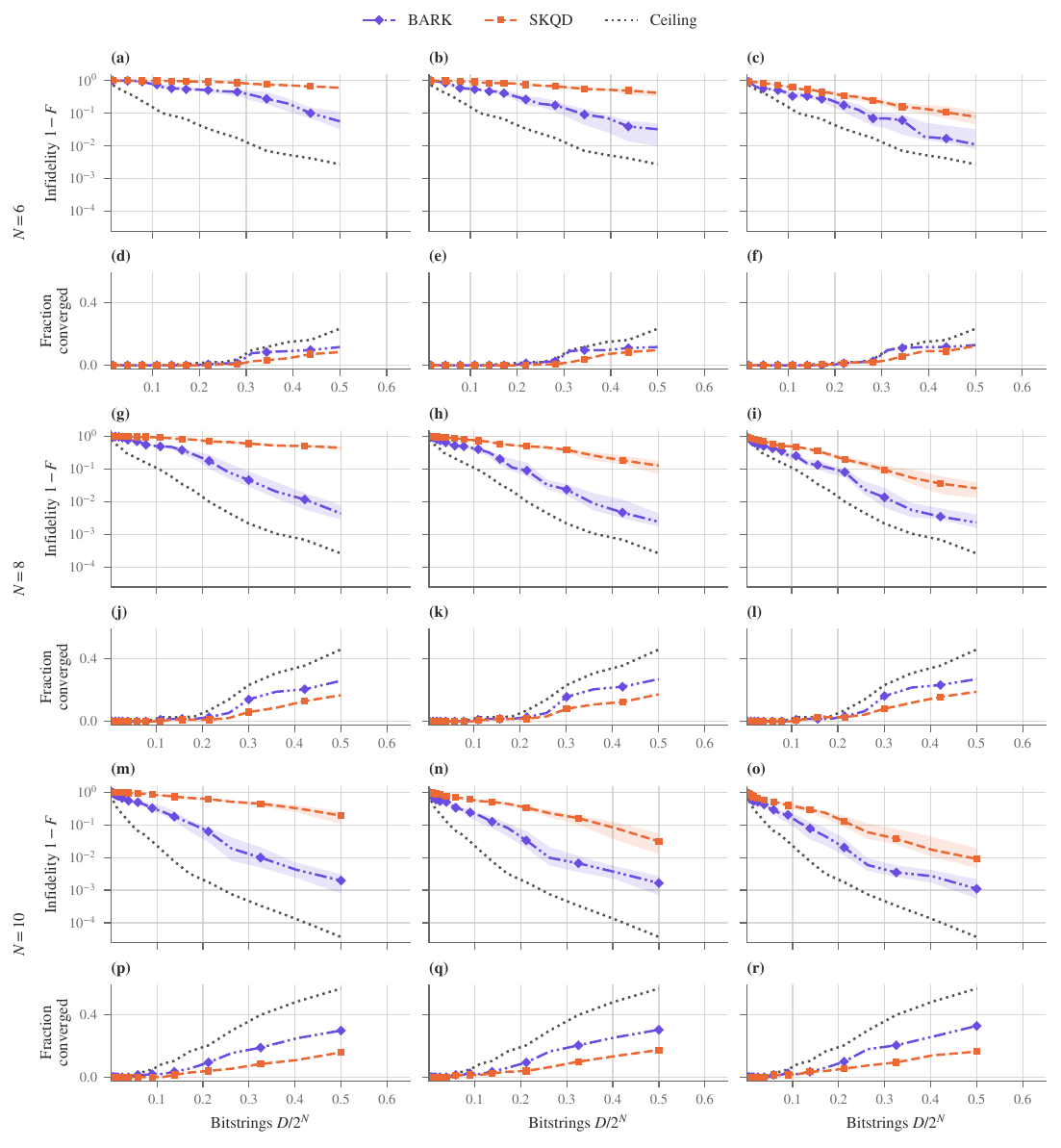}
    \caption{Infidelity and converged fraction of runs with SKQD and BARK for different system sizes. The upper part (a), (b), (c) and (d) shows $N=6$ (all with 154 runs), (e)-(j) show $N=8$ (all with 185 runs) and (k)-(p) show $N=10$ (all with 201 runs). Here, the data is divided into bins of the initial overlap, from left to right: $|\langle b_0|\psi_0\rangle|^2 \leq 2.0\times 10^{-3}$, $2.0\times 10^{-3} < |\langle b_0|\psi_0\rangle|^2 \leq 0.02$, $|\langle b_0|\psi_0\rangle|^2 > 0.02$. The horizontal axis is the subspace size. This is the same data as \cref{fig:ClusteredBySystemSize}, only clustered by initial state overlap.}
    \label{fig:SysSizOverlap}
\end{figure*}

One major bias so far is the restriction to $N=12$. To resolve this bias, \cref{fig:SysSizGSDensity} shows the results where for each $N$, the data is divided such that each bin contains an equal amount of densities of the ground state. Complementary, \cref{fig:SysSizOverlap} shows the same but for bins in the initial overlap. In all cases of $N$, no qualitative differences can be found.

\subsection{Different Statistics}
\label{subapp:Statistics}

\begin{figure*}
    \centering
    \includegraphics[width=\textwidth]{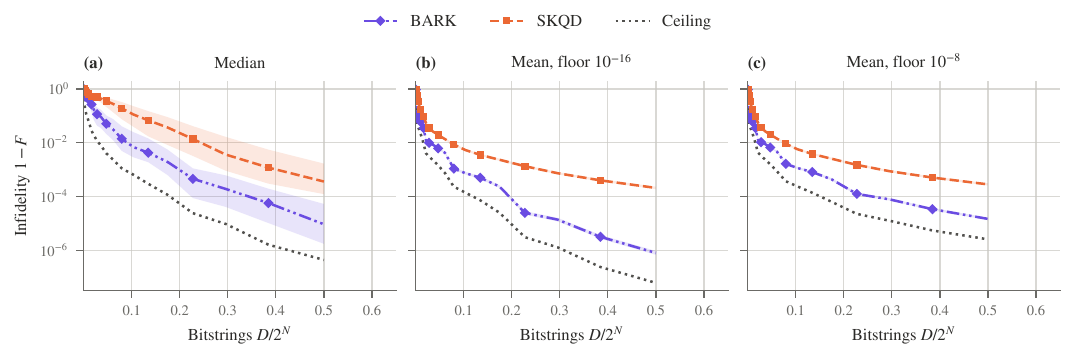}
    \caption{Infidelity plots for all data shown with three different statistic measures. (a) uses the median with the range for the band from $45\%-55\%$ as used throughout this work. (b) and (c) show the same runs but using the mean and the standard error, each with a different noise floor definition. (b) has $10^{-16}$ and (c) is using $10^{-8}$. All plots show 4280 runs. The horizontal axis is the subspace size. This is all data shown in \cref{fig:ClusteredBySystemSize} for $N=12$.}
    \label{fig:Statistics}
\end{figure*}

Finally, one impactful choice is made in terms of the statistics. Either the mean with a standard error or the median with the range from $45\%-55\%$ of the runs is used to display an average over all runs. In \cref{fig:Statistics}, the two options are compared, where for the first, also two different noise floors are used to showcase the impact. For the figures using the mean, the curves have sudden jumps and BARK follows these jumps in the ceiling while not matching the exact curve. This has to be expected as one run with a low infidelity will influence the mean significantly, while the median is less affected. This is also the reason the median is not strongly dependent on the noise floor, while the mean will change with the choice of the noise floor. 

Therefore, choosing the mean as the plotted quantity means that single events differing from the rest will affect the results noticeably. Consequently, we show the median instead throughout this work.

Additionally, we analyse the effect of plotting SKQD with the subspace dimension lower than $D$ instead of the exact size. This is necessary to be able to average over all runs, but shifts the data. Because SKQD's subspace grows in jumps, it is smaller than $D$ in 65--86\% of all (run, budget) pairs, by a median of 4--6\% of $D$. Re-evaluating the same SKQD runs at exactly $D$ bitstrings (the first
$D$ distinct bitstrings in sampling order) changes the median $\log_{10}(1-F)$ by at most $0.06$ decades and the converged fraction by at most $0.003$. It lowers the share of (run, budget) pairs in
which BARK reaches the lower infidelity by only 2--4 percentage points.

\clearpage

\section{Counterexample to BARK}
\label{app:counterexamples}
\label{app:det-bark}

While the Hamiltonians investigated in \cref{sec:hamiltonian}
are chosen to cover a wide range of physically relevant cases,
here we deliberately construct an artificial Hamiltonian for
which SKQD outperforms BARK. This example illustrates a case
in which the full time evolution employed by SKQD facilitates
the identification of relevant ground-state configurations.

The main idea behind the counterexample is to construct a
Hamiltonian in which locally promising bitstrings are
irrelevant to the ground state.

Note that SKQD would also scale exponentially for this Hamiltonian on average if the initial state was picked randomly.
Moreover, this example identifies a weakness of BARK specifically, not a quantum advantage of SKQD.
A probabilistic realisation of BARK as well as the classical ``sparse guided eigenwalks'' algorithm from Ref.~\cite{Chin2026} would find the ground state in polynomial time.

\subsection{Hamiltonian construction}
\label{app:counterexample-hamiltonian}

Consider a complete binary tree $T_m$ of depth $m\geq 2$ with root $s$ and children $r_1,r_2$. Introducing three additional bitstrings $a,y,c$, we define the Hamiltonian
\begin{equation}
\label{eq:counterexample-hamiltonian}
\begin{aligned}
H_m ={}& -A_{T_m}
-2(\ket{s}\bra{a}+\mathrm{h.c.})\\
&-\sum_{j=1}^2(\ket{a}\bra{r_j}+\mathrm{h.c.})\\
&+\frac{1}{2}[(\ket{s}-\ket{a})\bra{y}
+\mathrm{h.c.}]\\
&+m\ket{y}\bra{y}
-2(\ket{y}\bra{c}+\mathrm{h.c.})\\
&-10\ket{c}\bra{c},
\end{aligned}
\end{equation}
where $A_{T_m}$ denotes the adjacency matrix of the binary tree and $\ket{s}$ is chosen as the initial state.

\begin{figure}[t]
    \centering
    \includegraphics[width=0.6\columnwidth]
        {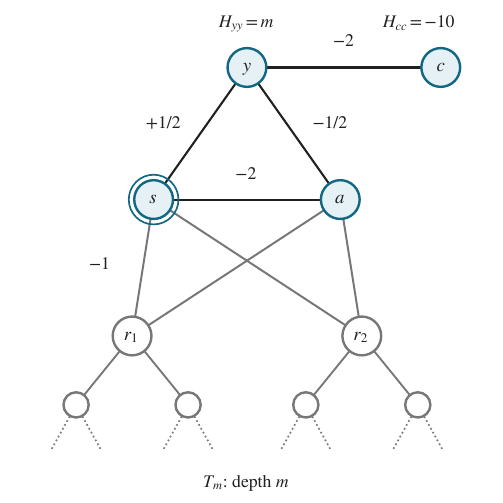}
    \caption{
        Connectivity graph of the Hamiltonian constructed
        for the BARK counterexample.
        Blue vertices constitute the ground-state support,
        while gray vertices have vanishing ground-state
        amplitudes. The initial state $s$ is indicated by
        a double outline. All gray edges have coupling
        strength $-1$. Diagonal matrix elements vanish
        unless explicitly indicated.
    }
    \label{fig:bark-deterministic}
\end{figure}

The idea behind this construction (\cref{fig:bark-deterministic}) is to introduce an energetically favorable bitstring $c$ that can only be accessed through the energetically unfavorable bitstring $y$. Due to the large diagonal energy of $y$ and its relatively weak coupling to $s$ and $a$, BARK preferentially explores the binary tree.

In the following, we show that the ground state has support on only four computational basis states, that BARK requires exponentially many bitstring selections to approximate it, and that SKQD is able to recover it with polynomial resources.

\subsection{Ground-state properties}
\label{app:counterexample-ground-state}

To determine the ground state of the Hamiltonian in
\cref{eq:counterexample-hamiltonian}, we introduce the
symmetric and antisymmetric states
\[
    \ket{\pm}=\frac{\ket{s}\pm\ket{a}}{\sqrt{2}}.
\]
Since $s$ and $a$ couple identically to the non-root tree vertices, their contributions cancel for the antisymmetric state, i.e.,
\[
    \bra{r_j}H_m\ket{-}=0,
    \qquad j\in\{1,2\}.
\]
Their contributions towards $y$, however, interfere constructively, yielding
\[
    \bra{y}H_m\ket{-}=\frac{1}{\sqrt{2}}.
\]
Consequently, the subspace spanned by $\{\ket{-},\ket{y},\ket{c}\}$ is invariant under $H_m$, with the restricted Hamiltonian
\[
    H_-=
    \begin{pmatrix}
        2 & 1/\sqrt{2} & 0\\
        1/\sqrt{2} & m & -2\\
        0 & -2 & -10
    \end{pmatrix}.
\]
In the complementary sector, the symmetric state $\ket{+}$ has diagonal energy $-2$ and couples to $r_1,r_2$ with strength $-\sqrt{2}$.
Using $2|uv|\leq |u|^2+|v|^2$ to bound the contribution of each coupling, the energy of any normalized state in this sector is bounded below by
\[
    E_+\geq -2-2\sqrt{2}>-5.
\]
Since $\bra{c}H_m\ket{c}=-10$, the variational principle implies that the lowest energy of the antisymmetric sector is at most $-10$. The ground state must therefore lie entirely within this sector.

We can write the ground state as: 
\[
    \ket{G}=A\ket{-}+B\ket{y}+C\ket{c}.
\]
Then the eigenvalue equation yields
\[
\begin{aligned}
    A&=-\frac{B}{\sqrt{2}(2-E_0)},\\
    \frac{B}{C}
    &=\frac{2}{
        m-E_0-\frac{1}{2(2-E_0)}
    },\\
    E_0&=-10-2\frac{B}{C}.
\end{aligned}
\]
Since the term $m\ket{y}\bra{y}$ is positive semidefinite and the remaining terms in $H_m$ have bounded operator norm, $E_0$ is bounded independently of $m$. The above relations therefore imply that
\[
    E_0=-10-\Theta(m^{-1}),
\]
and, after normalization,
\[
\begin{aligned}
    |A|,|B|&=\Theta(m^{-1}),\\
    |C|^2&=1-\Theta(m^{-2}).
\end{aligned}
\]
The ground state thus has support on precisely four computational basis states, namely $s,a,y,c$, while all non-root tree vertices have vanishing ground-state amplitudes. The initial ground-state overlap is given by
\[
    |\braket{s|G}|^2
    =\frac{|A|^2}{2}
    =\Theta(m^{-2}).
\]
The smallest nonzero ground-state probability also scales as $\Theta(m^{-2})$.

Furthermore, the two remaining eigenvalues of $H_-$ are positive, as follows from eigenvalue interlacing and the positive definiteness of its upper-left
$2\times2$ principal submatrix.
Together with the lower energy bound on the complementary sector, this establishes a spectral gap of $\Omega(1)$. The spectral bandwidth is $\mathcal{O}(m)$.

\subsection{Exponential scaling of BARK}
\label{app:counterexample-bark}

Having established that the non-root tree vertices do not contribute to the ground state, we now illustrate that BARK selects all of them before discovering bitstrings $y$ and $c$.

For the selected pool $P$, let $\ell$ denote the most recently selected bitstring and define the anchor energy $E_a=\min_{z\in P}H_{zz}$.
Using the imaginary-time selection score $q=q_\tau(x\mid\ell)$, we define
\[
    R=\sqrt{\frac{q}{1-q}}
    =\frac{|\beta|}
    {\Delta+\Omega\coth(\tau\Omega/2)},
\]
where $\beta=2H_{x\ell}$, $\Delta=H_{xx}-E_a$ and $\Omega=\sqrt{\Delta^2+|\beta|^2}$.
Since $R$ is monotonically increasing in $q$, the comparison of the scores is equivalent to the comparison of the corresponding values of $R$.

Starting from $\ket{s}$, the anchor energy remains $E_a=0$ until $\ket{c}$ is selected.
All non-root tree candidates are connected to their respective selected parent by couplings of magnitude $1$ and have vanishing diagonal energies, yielding:
\[
    R_{\mathrm{tree}}=\tanh(\tau).
\]
For $y$, the couplings to $s$ and $a$ have magnitude
$1/2$ and its diagonal energy is $m$, such that
\[
    R_y=
    \frac{1}{
        m+\sqrt{m^2+1}
        \coth\left(\tau\sqrt{m^2+1}/2\right)
    }.
\]
Using the monotonicity of $z\coth(\tau z/2)$ for $z>0$,
we obtain
\[
    R_y<\tanh(\tau/2)<R_{\mathrm{tree}}.
\]
Consequently, the selection scores satisfy
\[
    q_y(\tau)<q_{\mathrm{tree}}(\tau)
    \qquad \forall\,\tau>0.
\]
The first bitstring selected after $s$ is $a$, since $|H_{as}|=2$ and $H_{aa}=0$.
Subsequently, as long as unselected tree vertices remain, at least one of them is present in the persistent candidate pool with a score larger than that of $y$. Since $c$ can only be reached through $y$, BARK must select all $2^{m+1}-2$ non-root tree vertices before discovering $c$.

Hence, the number of bitstring selections required to recover the ground-state support scales as
\[
    K_{\mathrm{det}}=\Theta(2^m),
\]
independent of the choice of $\tau>0$.

Moreover, as shown in \cref{app:counterexample-ground-state}, bitstring $c$ carries most of the ground-state probability. Before selecting $c$, the squared
ground-state overlap of any normalized state $\ket{\phi}$ in the BARK subspace therefore satisfies
\[
    |\braket{\phi|G}|^2
    \leq 1-|\braket{c|G}|^2
    =\mathcal{O}(m^{-2}).
\]
Consequently, even reaching a fixed nonzero ground-state fidelity requires exponentially many bitstring selections for sufficiently large $m$.

\subsection{Polynomial convergence of SKQD}
\label{app:counterexample-skqd}

The ground-state sparsity, the initial overlap, the smallest nonzero ground-state probability, and the spectral properties derived above satisfy the conditions for polynomial convergence of SKQD.
Here, we explicitly establish polynomial sampling complexity by considering time evolution of the initial state $\ket{s}$ for a time $t=1/m$.

We decompose the Hamiltonian as
\[
    H_m=m\ket{y}\bra{y}+V,
\]
where $\|V\|=\mathcal{O}(1)$ due to the bounded row sparsity and matrix elements of $V$. The diagonal contribution of $y$ is treated exactly,
while the remaining terms are expanded using the Dyson series in the interaction picture. Since $\|V\|t=\mathcal{O}(m^{-1})$, the expansion
is controlled independently of the Hilbert-space dimension.

The transition amplitude for $a$ is, to leading order:
\[
    \bra{a}e^{-iH_mt}\ket{s}
    =2it+\mathcal{O}(m^{-2}),
\]
while for $y$ we obtain
\[
\begin{aligned}
    \bra{y}e^{-iH_mt}\ket{s}
    &=-\frac{i}{2}\int_0^t
        e^{-im(t-t')}\,\mathrm{d}t'
        +\mathcal{O}(m^{-2})\\
    &=\frac{e^{-imt}-1}{2m}
        +\mathcal{O}(m^{-2}).
\end{aligned}
\]
Since $c$ is only accessible from $s$ through $y$, its leading contribution is of second order,
\[
\begin{aligned}
    \bra{c}e^{-iH_mt}\ket{s}
    &=\frac{i}{m}\int_0^t
        (e^{-imt'}-1)\,\mathrm{d}t'
        +\mathcal{O}(m^{-3})\\
    &=\frac{1-e^{-imt}-imt}{m^2}
        +\mathcal{O}(m^{-3}).
\end{aligned}
\]
Evaluating these expressions at $t=1/m$ and taking their absolute squares yields the measurement probabilities:
\[
\begin{aligned}
    P_a&=\Theta(m^{-2}),\\
    P_y&=\Theta(m^{-2}),\\
    P_c&=\Theta(m^{-4}).
\end{aligned}
\]
Furthermore, since $\|V\|t=\mathcal{O}(m^{-1})$ and the initial state is unaffected by the diagonal term $m\ket{y}\bra{y}$, the probability of remaining
in the initial state satisfies
\[
    P_s=1-\mathcal{O}(m^{-2}).
\]
The probability of not measuring a bitstring $x$ in $N_{\mathrm{shots}}$ independent shots is bounded by
\[
    (1-P_x)^{N_{\mathrm{shots}}}
    \leq e^{-N_{\mathrm{shots}}P_x}.
\]
Since the smallest measurement probability among the ground-state configurations scales as $\Theta(m^{-4})$, a union bound over the four
configurations shows that the entire ground-state support is recovered with constant success probability using
\[
    N_{\mathrm{shots}}=\mathcal{O}(m^4)
\]
shots. The resulting subspace contains the exact ground state and its dimension is at most polynomial in $m$.

Finally, the binary tree can be encoded by assigning integer labels $1,\dots,2^{m+1}-1$ to its vertices, with the children of vertex $j$ given by $2j$ and
$2j+1$ whenever these exist. Assigning three additional labels to $a,y,c$ therefore requires only $m+2$ qubits, with unused basis states decoupled from the graph. The Hamiltonian has constant row sparsity, and its nonzero matrix elements and neighboring configurations can be computed efficiently.

Under the sparse-oracle Hamiltonian simulation model, the required time evolution can therefore be implemented with polynomial resources. A simulation error of $\mathcal{O}(m^{-5})$ in the measurement probabilities suffices to preserve their asymptotic scaling for the ground-state configurations.

Since the dimension of the sampled subspace is also polynomially bounded, the subsequent classical diagonalization requires polynomial resources.
Consequently, SKQD converges with polynomial resources, whereas BARK requires exponentially many bitstring selections for this Hamiltonian family.

\subsection{Polynomial time classical solutions}

As mentioned before, this problem is classically easy to solve.
For instance, a simple breadth-first search along the non-zero links in the graph will converge after just two steps having selected a total of 10 bitstrings.
Thus, the cost is not only polynomial, it is $\ordnung{1}$.
This procedure is realised by the ``sparse guided eigenwalks'' algorithm from Ref.~\cite{Chin2026}.

Alternatively, one could easily introduce a random component to BARK so that the highest weight wouldn't guarantee selection.
Instead, the sampling probability would be determined by the weights.
This algorithm could also be designed with guaranteed polynomial convergence since the crucial bitstring $y$ is proposed with non-zero weight.
In fact, choosing a very short imaginary time would even allow to make such a probabilistic BARK equivalent to SKQD in this example.

\section{Instant energy estimator}\label{sec:energy_estimator}

For both algorithms, convergence monitoring is desirable as the subspace is constructed. However, repeatedly diagonalizing the projected Hamiltonian introduces considerable computational cost. As an alternative to classical diagonalization of the full constructed subspace so far, we introduce an energy estimator that recursively updates an approximation to the ground-state energy upon adding a new bitstring. This requires only a single application of the Hamiltonian per iteration and can be used to formulate an inexpensive stopping criterion.

We start with some initial bitstring $\psi_0$ and set $v_0=\psi_0$ so that the initial energy is $E_0=v_0\cdot H v_0$.
Then proceed by induction in the following way.

Let $\psi_{i+1}$ be a bitstring that has been newly added to the `Krylov' space and $v_i$ the current normalised ground state estimator $\norm{v_i}=1$.
Then $v_i \cdot \psi_{i+1}=0$ since all bitstrings are orthogonal.
Thus, $v_i,\psi_{i+1}$ define an orthonormal basis of a 2D subspace onto which we can project the Hamiltonian $H$
\begin{align} \label{eq:new_ham}
	H_{i+1} &= \begin{pmatrix} v_i\cdot H v_i & v_i \cdot H \psi_{i+1} \\ \psi_{i+1} \cdot H v_i & \psi_{i+1} \cdot H \psi_{i+1}\end{pmatrix}\\
	&=\begin{pmatrix} E_i & v_i \cdot \phi_{i+1} \\ \phi_{i+1} \cdot v_i & c_{i+1}\end{pmatrix}\,,
\end{align}
where we have defined
\begin{align}
	E_i &\coloneqq v_i\cdot H v_i\,,\\
	\phi_{i+1} &\coloneqq H \psi_{i+1}\,,\\
	c_{i+1} &\coloneqq \psi_{i+1} \cdot \phi_{i+1}
\end{align}
Now this matrix can be diagonalised analytically.
Selecting the smaller eigenvalue, i.e.\ the minimal energy achievable in this subspace, we obtain the following prescription.

We use the ansatz
\begin{align}
	v_{i+1} &= \alpha_{i+1} v_i + \beta_{i+1} \psi_{i+1}\label{eq:ground_state_ansatz}
\end{align}
for the next ground state estimator.
The coefficients $\alpha_{i+1}$, $\beta_{i+1}$ minimising the next energy estimator $E_{i+1}$ are given by the diagonalisation described above.
We find
\begin{align}
	\beta' &\coloneqq 2\phi_{i+1}\cdot v_i                                                     \,,\\
	\gamma &\coloneqq \sqrt{(E_i - c_{i+1})^2  + \abs*{\beta'}^2}\,,\\
	\alpha' &\coloneqq E_i - c_{i+1} - \gamma                               \,,\\
	\br{\alpha_{i+1},\beta_{i+1}} &= \frac{1}{\sqrt{\abs*{\alpha'}^2+\abs*{\beta'}^2}} \br{\alpha',\beta'}\,,\\
	E_{i+1} &= \frac12 (E_i + c_{i+1} - \gamma)                     \,.
\end{align}
Note that $E_{i+1}=v_{i+1}\cdot H v_{i+1}$ holds exactly which means that $E_{i+1}$ is a true variational estimator and upper bound for the ground state energy.
On the other hand, the ansatz~\eqref{eq:ground_state_ansatz} does not necessarily lead to the state with the smallest energy within the current `Krylov' subspace.

From an algorithmic perspective, it makes sense to store the accumulated variables
\begin{align}
	\tilde \alpha_i &\coloneqq \prod_{j=1}^i \alpha_j\\
	&= \tilde \alpha_{i-1} \alpha_i
\end{align}
with $\tilde \alpha_0 \coloneqq 1$ in addition raw tuples $\alpha_{i}$, $\beta_{i}$ since they allow constant-time access to the coefficients
\begin{align}
	(v_i)^k &= \beta_k \prod_{j=k+1}^i \alpha_j\\
	&= \beta_k \frac{\tilde \alpha_i}{\tilde \alpha_k}\,.
\end{align}
For consistency we also define $\beta_0 \coloneqq 1$.

This entire update has a classical runtime complexity of $\ordnung{s}$ where $s$ denotes the sparsity of the Hamiltonian $H$.
Bookkeeping of up to $n$ bitstrings might come with an additional overhead of $\ordnung{\mathrm{polylog}(\dim(H))} + \ordnung{\mathrm{polylog}(n)}$.
This overhead is unavoidable even in quantum computations.

\end{document}